\documentclass[11pt,a4paper]{article}
\usepackage{jheppub}
\usepackage{subfigure}
\usepackage{cases}
\usepackage{multirow}

\title{Spontaneous scalarization of $Q$-balls}

\author[a]{Qian Chen,}
\author[b, c]{Li Li,}
\author[b,c,d]{Zhuan Ning}

\affiliation[a]{School of Physics, Xi’an Jiaotong University, Xi’an 710049, China}
\affiliation[b]{Institute of Theoretical Physics, Chinese Academy of Sciences, Beijing 100190, China}
\affiliation[c]{School of Fundamental Physics and Mathematical Sciences, Hangzhou Institute for Advanced Study, UCAS, Hangzhou 310024, China}
\affiliation[d]{University of Chinese Academy of Sciences, Beijing 100049, China}

\emailAdd{qchen@xjtu.edu.cn}
\emailAdd{liliphy@itp.ac.cn}
\emailAdd{ningzhuan17@mails.ucas.ac.cn}

\abstract{
We conduct a comprehensive investigation of the spontaneous scalarization of $Q$-balls from the perspectives of stationary configurations, stability analysis, and dynamical simulations.
Based on linear perturbation analysis, we find that when a real scalar field is nonminimally coupled to a $Q$-ball, the tachyonic instability develops once the coupling strength exceeds a critical value.
This critical coupling strength is determined by the self-interaction potential of the $Q$-ball, and the quantitative relationship between them can be described by the WKB approximation.
Through nonlinear dynamical simulations, we demonstrate that the real scalar field dynamically develops around the $Q$-ball and extracts a substantial amount of energy from it.
The system eventually relaxes to a configuration in which the $Q$-ball coexists with the real scalar field, which we refer to as a scalarized $Q$-ball.
During this process, most of energy extracted by the real scalar field is released in the form of scalar radiation.
Consequently, scalarized $Q$-balls have lower energy and are thermodynamically favored.
We further investigate the existence domain of scalarized $Q$-balls and the relationships among their physical properties.
These results demonstrate, on the one hand, that solitons may possess additional degrees of freedom and, on the other hand, provide further evidence for the universality of spontaneous scalarization.
}


\arxivnumber{}

\begin{document}
	
\maketitle

\section{Introduction}
Spontaneous scalarization is a common phenomenon in compact objects that has been extensively studied \cite{Doneva:2022ewd}. 
It is characterized by the dynamical generation of a real scalar field on the background of a compact object under an arbitrarily small perturbation, eventually leading to a coexistence state of the real scalar field and the compact object, a process known as spontaneous scalarization \cite{Damour:1993hw,Damour:1996ke}.
The underlying mechanism of this phenomenon is the tachyonic instability \cite{Felder:2000hj,Felder:2001kt}.
For example, consider a real scalar field perturbation with an effective mass squared $\mu^{2}$ in a Minkowski spacetime background,
\begin{equation}
	\partial^{\mu}\partial_{\mu}\delta\phi-\mu^{2}\delta\phi=0.
\end{equation}
If the effective mass squared is positive, $\mu^{2}>0$, the perurbation equation admits oscillatory wave solutions, causing the perturbation to dissipate.
However, for the case of a negative effective mass squared, $\mu^{2}<0$, the scalar field exhibits an exponentially growing instability, namely the tachyonic instability.
In the background of compact objects, some theoretical models can generate a finite region in the vicinity of the compact object where the effective mass squared becomes negative \cite{Harada:1997mr}, leading to the emergence of unstable bound states. At the nonlinear level, the scalar field grows locally around and becomes bound to the compact object \cite{Novak:1998rk}.
The tachyonic instability is gradually suppressed as the scalar field grows, eventually resulting in the formation of stable scalar hair.
Such an end state is referred to as a scalarized compact object.

A natural question is how such a finite region with negative effective mass squared can be generated.
The answer lies in nonminimal coupling interactions.
A broad class of scalarization models incorporate an additional nonminimal coupling between a real scalar field and an external source, with the interaction term given by $\mathcal{L}_{f}=-f(\phi)I$.
In this case, the effective mass squared of the scalar field is given by $\mu^{2}=m^{2}+\frac{df}{d\phi^{2}}I$, where $m>0$ is the mass of the scalar field.
Expanding the coupling function in a Taylor series, $f(\phi)=f_{0}+f_{1}\phi+f_{2}\phi^{2}+o(\phi^{3})$, the existence of a scalar-free background solution with $\phi=0$ requires $f_{1}=0$.
Whether the constant term $f_{0}$ vanishes depends on whether the external source is included as a component of the background solution.
Therefore, the effective mass squared of the scalar field can be further expressed as $\mu^{2}=m^{2}+f_{2}I$.
Consequently, the existence of a region with negative effective mass squared depends on whether the correction term $f_{2}I$ is locally negative and sufficiently large in magnitude to overcome the bare mass contribution.
Depending on the nature of the external source, scalarization models can generally be classified into two categories.
In one category, the external source is provided by the gravitational field \cite{Antoniou:2017acq,Doneva:2017bvd,Silva:2017uqg,Doneva:2017duq,Brihaye:2019puo,Dima:2020yac,Herdeiro:2020wei}, whereas in the other, it is composed of matter field \cite{Whinnett:1999sc,Alcubierre:2010ea,Ruiz:2012jt,Herdeiro:2018wub}.
In both cases, the coupling paramter $f_{2}$ admits a critical value, above which spontaneous scalarization is triggered.

As analogues of compact objects, non-topological solitons have also received considerable attention \cite{Lee:1991ax,Zhou:2024mea}.
Among them, the simplest and most representative example is the $Q$-ball \cite{Coleman:1985ki}, a class of spherically symmetric nonlinear field configurations composed of a self-interacting complex scalar field.
Here, the symbol $Q$ denotes the conserved Noether charge associated with the global $U(1)$ symmetry of the model.
These objects naturally arise in supersymmetric extensions of the Standard Model \cite{Kusenko:1997zq,Kusenko:1997vi} and can be abundantly produced in the early Universe, making them promising dark matter candidates \cite{Kusenko:1997si,Kusenko:2001vu,Shoemaker:2009kg}.
Investigations of  their formation mechanisms and dynamical properties have revealed a variety of cosmological implications, including the baryon asymmetry problem \cite{Enqvist:1997si,Enqvist:1998en,Kasuya:1999wu,Kasuya:2000wx}, cosmological phase transitions \cite{Frieman:1988ut,Kusenko:1997hj}, and gravitational wave production \cite{Kusenko:2008zm}.
Interestingly, despite the absence of gravitational interactions, these objects share several physical properties with compact objects at multiple levels.
At the level of equilibrium configurations, they possess an interface that confines the matter within a localized region, can be coupled to electromagnetic fields to form charged configurations \cite{Lee:1988ag,Anagnostopoulos:2001dh,Arodz:2008nm,Tamaki:2014oha,Gulamov:2015fya,Heeck:2021zvk,Heeck:2021gam}, and can acquire rotational degrees of freedom to construct rotating solutions \cite{Volkov:2002aj,Kleihaus:2005me,Kleihaus:2007vk,Brihaye:2008cg,Campanelli:2009su}.
At the linear perturbation level, similar to the superradiance phenomenon of black holes \cite{Brito:2015oca}, they exhibit an energy extraction mechanism during scattering processes \cite{Saffin:2022tub,Cardoso:2023dtm,Zhang:2024ufh,Zhang:2025oud,Zhang:2025nqr}.
Moreover, the horizon of black holes has been shown to exhibit topological transitions analogous to those occurring in fluid interfaces \cite{Gregory:1993vy,Cardoso:2006ks,Lehner:2010pn}, and such hydrodynamic properties have also been demonstrated to emerge on the interfaces of $Q$-balls \cite{Chen:2024axd,Chen:2025tny}.
At the nonlinear dynamical level, which is the main focus of this work, we investigate whether $Q$-balls can also undergo a dynamical transition analogous to the spontaneous scalarization process of compact objects.

A key question is the origin of the external source in the nonminimal coupling term responsible for spontaneous scalarization.
For compact objects, gravitational effects provide the binding mechanism responsible for maintaining the configurations and generate the external source for triggering spontaneous scalarization.
In contrast, $Q$-balls exist without gravitational binding, relying instead on the self-interaction of the complex scalar field to provide a condensation mechanism that counteracts dispersion.
This motivates us to consider the possibility that the self-interaction potential, which is responsible for the formation of $Q$-balls, may also serve as the external source contributing to the effective mass squared of an additional real scalar field.
Based on this idea, we systematically investigate spontaneous scalarization of $Q$-balls through stationary solutions, linear perturbation analysis, and nonlinear dynamical simulations.
Such a study not only reveals a close dynamical analogy between $Q$-balls and compact objects, but also demonstrates that spontaneous scalarization is not an exclusive phenomenon of gravitational systems, but may represent a more general mechanism in nonlinear field theories.

The organization of the paper is as follows.
In section \ref{sec:II},  we introduce the theoretical model, which consists of a real scalar field nonminimally coupled to a self-interacting complex scalar field, and present the stationary configurations of the background $Q$-balls.
In section \ref{sec:III}, we consider linear perturbations of the real scalar field on the $Q$-ball background and reveal the emergence of tachyonic instability.
In section \ref{sec:IV}, we perform nonlinear dynamical simulations to demonstrate the spontaneous scalarization process, in which the real scalar field dynamically grows on the $Q$-ball background.
In section \ref{sec:V}, we investigate the end states of spontaneous scalarization and study the stationary properties of the resulting scalarized $Q$-balls.
Finally, we summarize our results and discuss future prospects in section \ref{sec:VI}.

\section{Model}\label{sec:II}
In this work, we consider a model of a self-interacting complex scalar field nonminimally coupled to a real scalar field, with the Lagrangian density given by 
\begin{equation}
	\mathcal{L}=-\partial_{\mu}\tilde{\psi}\partial^{\mu}\tilde{\psi}^{*}-\partial_{\mu}\tilde{\phi}\partial^{\mu}\tilde{\phi}-f(\tilde{\phi})V\left(|\tilde{\psi}|\right).
\end{equation}
To ensure the existence of $Q$-balls, the self-interaction potential of the complex scalar field should grow more slowly than its quadratic mass term near the vacuum \cite{Rosen:1968mfz}.
We therefore choose a polynomial potential with a cubic damping term
\begin{equation}
	V(|\tilde{\psi}|)=m^{2}|\tilde{\psi}|^{2}-\lambda^{2}|\tilde{\psi}|^{3}+\tilde{\kappa}^{2}|\tilde{\psi}|^{4},
\end{equation}
where the quartic term ensures that the potential remains positive definite.
Meanwhile, to ensure that the sigh of the coupled self-interaction term is preserved throughout the dynamical evolution, we choose the nonminimal coupling function to be a positive-definite exponential function
\begin{equation}
	f(\tilde{\phi})=e^{\tilde{\alpha}\tilde{\phi}^{2}}.
\end{equation}
By introducing dimensionless variables
\begin{equation}
	x=m\tilde{x},\quad\psi=\frac{\lambda^{2}}{m^{2}}\tilde{\psi},\quad\phi=\frac{\lambda^{2}}{m^{2}}\tilde{\phi},\quad\kappa^{2}=\frac{m^{2}\tilde{\kappa}^{2}}{\lambda^{4}},\quad\alpha=\frac{m^{4}\tilde{\alpha}}{\lambda^{4}},
\end{equation}
which amount to rescaling the units of coordinates and energy, the self-interaction potential reduces to the simple one-parameter form
\begin{equation}
	V(|\psi|)=|\psi|^{2}-|\psi|^{3}+\kappa^{2}|\psi|^{4},\label{eq:2.5}
\end{equation}
while the form of the nonminimal coupling function remains unchaged
\begin{equation}
	f(\phi)=e^{\alpha\phi^{2}}.
\end{equation}
In what follows, we fix the potential parameter $\kappa^{2}=1$ for definiteness and vary the coupling parameter $\alpha$ to investigate its effect on spontaneous scalarization.

Since spontaneous scalarization is a dynamical transition of matter that does not break spatial symmetry, spherical symmetry of the system can be preserved throughout the dynamical evolution.
In spherical coordinates $ds^{2}=-dt^{2}+dr^{2}+r^{2}\left(d\theta^{2}+\sin(\theta)^{2}d\varphi^{2}\right)$, the dynamics of the system is governed by the following coupled Klein-Gordon equations for the two scalar fields
\begin{equation}
	\begin{aligned}
		\left(-\partial^{2}_{t}+\partial^{2}_{r}+\frac{2}{r}\partial_{r}\right)\psi&=f(\phi)\frac{\partial V(|\psi|)}{\partial \psi^{*}},\\
		\left(-\partial^{2}_{t}+\partial^{2}_{r}+\frac{2}{r}\partial_{r}\right)\phi&=\alpha\phi f(\phi)V(|\psi|).
	\end{aligned}\label{eq:2.7}
\end{equation}
The two key physical quantities characterizing the system are the energy density and the particle-number density.
Among them, the energy density is given by
\begin{equation}
	\rho=\rho_{\psi}+\rho_{\phi}, \quad \rho_{\psi}=|\partial_{t}\psi|^{2}+|\partial_{r}\psi|^{2}+f(\phi)V(|\psi|),\quad\rho_{\phi}=\left(\partial_{t}\phi\right)^{2}+\left(\partial_{r}\phi\right)^{2},
\end{equation}
with the energy densities of the complex scalar field $\rho_{\psi}$ and the real scalar field $\rho_{\phi}$, while the particle-number density associated with the global $U(1)$ symmetry of the complex scalar field is
\begin{equation}
	j^{0}=i\left(\psi^{*}\partial_{t}\psi-\psi\partial_{t}\psi^{*}\right).\label{eq:2.9}
\end{equation}
The corresponding total energy and particle number are obtained by integrating these densities over the entire space
\begin{equation}
	\begin{aligned}
		E=&E_{\psi}+E_{\phi}=4\pi\int^{\infty}_{0}r^{2}\rho_{\psi} dr+4\pi\int^{\infty}_{0}r^{2}\rho_{\phi} dr,\\
		Q=&4\pi\int^{\infty}_{0}r^{2}j^{0} dr,
	\end{aligned}
\end{equation}
where $E_{\psi}$ and $E_{\phi}$ denote the contributions of the complex and real scalar fields to the total energy, respectively.

\begin{figure}
	\centering
	\includegraphics[width=.46\linewidth]{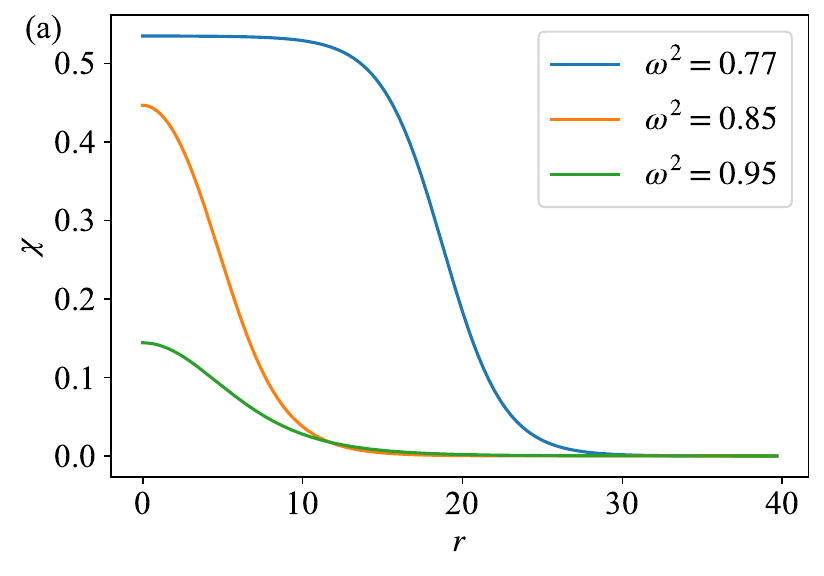}
	\includegraphics[width=.53\linewidth]{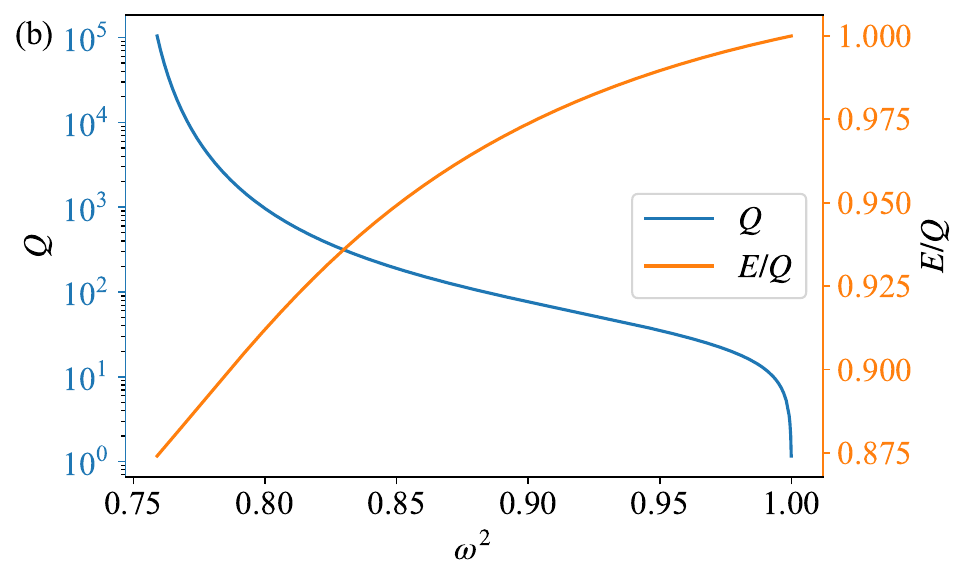}
	\caption{(a): Radial profiles of $Q$-balls, with different colors representing different oscillation frequencies.  (b): The particle number $Q$ and the energy per particle $E/Q$ as functions of the oscillation frequency.}
	\label{fig:1-2}
\end{figure}

We now introduce the initial state of the spontaneous scalarization transition, namely, the $Q$-ball configuration.
In this state, the real scalar field vanishes $\phi=0$, while the complex scalar field admits the following separation of variables
\begin{equation}
	\psi=e^{-i\omega t}\chi(r),
\end{equation}
where the oscillation frequency $\omega$ is taken to be positive and can be interpreted as the chemical potential, the thermodynamic quantity conjugate to the particle number.
The radial profile $\chi(r)$ of the $Q$-ball is determined by the following stationary equation derived from equations (\ref{eq:2.7})
\begin{equation}
	\frac{d^{2}\chi}{dr^{2}}+\frac{2}{r}\frac{d\chi}{dr}+\frac{d}{d\chi}\left[\frac{1}{2}\left(\omega^{2}\chi^{2}-V(\chi)\right)\right]=0.
\end{equation}
This equation can be interpreted as a Newtonian equation of motion, with the $Q$-ball solution corresponding to a trajectory that starts at a finite position and approaches the origin exponentially as time tends to infinity,
Two conditions determine the existence domain of $Q$-balls.
First, due to the presence of friction, the initial mechanical energy must exceed its final value.
Second, the trajectory must approach the origin exponentially at lare times.
These conditions yield the existence range $0.75=\omega^{2}_{-}<\omega^{2}<\omega^{2}_{+}=1$.
As shown in figure \ref{fig:1-2}(a), in the limit $\omega\rightarrow\omega_{-}$, the radial profile of the $Q$-ball approaches that of a uniform sphere with a sharp interface.
This limit is therefore referred to as the thin-wall limit.
In contrast, $Q$-balls near $\omega\rightarrow\omega_{+}$ lack a well-defined interface, and this limit is known as the thick-wall limit.
As shown in figure \ref{fig:1-2}(b), the relation between the particle number and the oscillation frequency indicates that the soliton stability criterion $dQ/d\omega<0$ is satisfied \cite{Lee:1991ax}.
Therefore, $Q$-balls in this model are expected to be dynamically stable against small perturbations of the complex scalar field, a conclusion confirmed by linear perturbation theory \cite{Chen:2025oxo}.
Furthermore, since the energy per particle is lower than the rest mass of a free particle $E/Q<1$, these $Q$-balls are energetically protected against decay into free particles and are thus referred to as absolutely stable solitons \cite{Graham:2001hr,Levkov:2017paj}.

\section{Tachyonic instability}\label{sec:III}
In the absence of nonminimal coupling to a real scalar field, linear perturbation analysis has shown that $Q$-balls with the self-interaction potential given by (\ref{eq:2.5}) possess no unstable growing modes and are therefore dynamically stable \cite{Chen:2025oxo}.
However, when an additional real scalar field is nonminimally coupled to the complex scalar field, the self-interaction potential inside the $Q$-ball can act as an effective potential well for the real scalar field.
This can give rise to growing bound states, triggering the tachyonic instability and thereby inducing spontaneous scalarization.

To this end, we introduce perturbations around the $Q$-ball background 
\begin{equation}
	\psi=e^{-i\omega t}\chi(r)+\delta\psi, \quad \phi=\delta\phi,	
\end{equation}
and derive the following linear perturbation equations from the dynamical equations (\ref{eq:2.7})
\begin{equation}
	\begin{aligned}
		\left(-\partial^{2}_{t}+\partial^{2}_{r}+\frac{2}{r}\partial_{r}-\frac{\partial^{2} V}{\partial \psi^{*}\partial\psi}(\chi)\right)\delta\psi-\frac{\partial^{2} V}{\partial \psi^{*2}}(\chi)\delta\psi^{*}=&0,\\
		\left(-\partial^{2}_{t}+\partial^{2}_{r}+\frac{2}{r}\partial_{r}-\alpha V(\chi)\right)\delta\phi =&0.
	\end{aligned}
\end{equation}
Since the background configuration contains no real scalar field, the above equations show that the perturbations of the complex and real scalar fields are decoupled and can therefore be solved independently.
As the perturbation of the complex scalar field does not contribute any unstable growing modes \cite{Chen:2025oxo}, we focus on the perturbation of the real scalar field in this work.
Under spherical symmetry, we decompose the perturbation as
\begin{equation}
	\delta\phi=e^{-i\Omega t}\frac{\delta\Phi(r)}{r}
\end{equation}
and the perturbation equation reduces to a Schr\"odinger-like equation
\begin{equation}
	-\frac{d^{2}}{dr^{2}}\delta\Phi(r) +U(r)\delta\Phi(r) = \Omega^{2}\delta\Phi(r),\label{eq:3.4}
\end{equation}
where the effective potential is given by
\begin{equation}
	U(r)=\alpha V(\chi(r)).
\end{equation}
Since the self-interaction potential is positive definite $V>0$, the effective potential develops a potential well for the negative coupling parameter $\alpha<0$.
When the potential well is sufficiently deep, it can support unstable bound states with negative eigenvalues $\Omega^{2}<0$.
This leads to purely imaginary eigenfrequencies $\Omega=\pm i\Gamma$, where the positive imaginary branch gives rise to an exponentially growing mode $\delta\phi\propto e^{\Gamma t}$, signaling the onset of tachyonic instability.

\begin{figure}
	\centering
	\includegraphics[width=.483\linewidth]{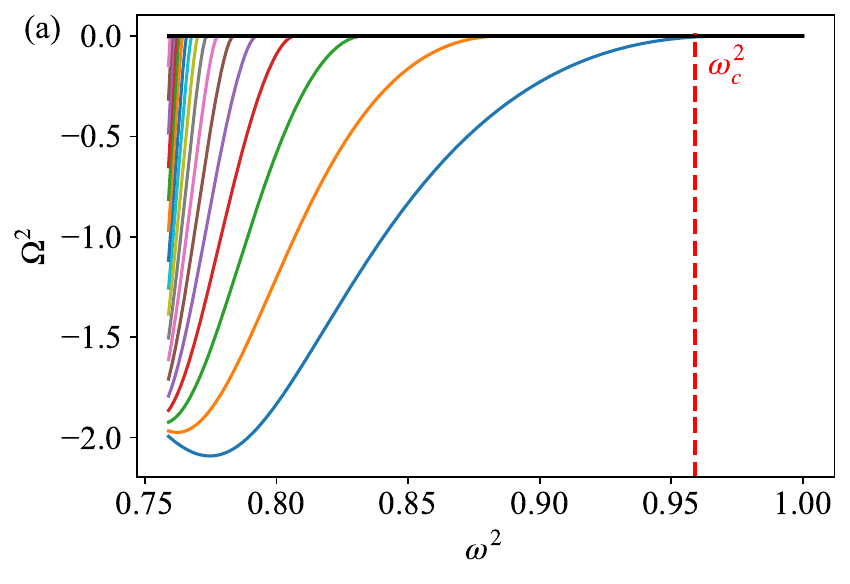}
	\includegraphics[width=.507\linewidth]{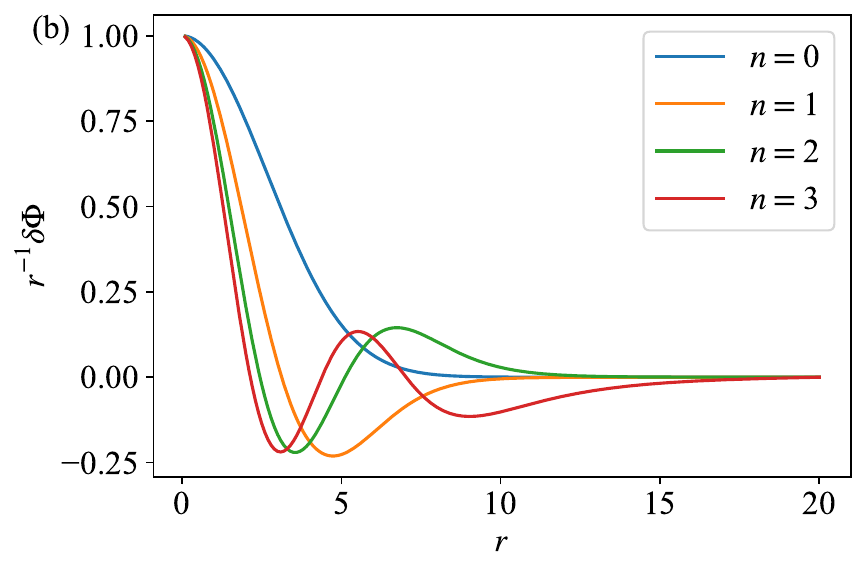}
	\caption{(a): The discrete spectrum of real scalar perturbations around the $Q$-ball induced by the nonminimal coupling with coupling parameter $\alpha=-10$.  (b): The radially rescaled perturbation eigenfunctions $r^{-1}\delta\Phi$ of a $Q$-ball with oscillation frequency $\omega^{2}=0.8$, where different colored curves correspond to different perturbation eigenvalues.}
	\label{fig:3-4}
\end{figure}

Figure \ref{fig:3-4}(a) shows the discrete spectrum of real scalar perturbations in the case of coupling parameter $\alpha=-10$.
For a fixed coupling parameter, there exists a critical $Q$-ball characterized by a critical oscillation frequency $\omega_{c}$, which divides the existence domain into two regions with distinct stability properties.
The tachyonic instability occur on the thin-wall side $\omega\in(\omega_-,\omega_c)$.
Moreover, the number of unstable modes increases as the thin-walll limit is approached.
This behavior can be understood from the geometric configuration of the $Q$-ball.
As shown in figure \ref{fig:1-2}(a), near the thin-wall limit, the $Q$-ball resembles a finite square potential whose width, corresponding to the geometric radius of the $Q$-ball, increases progressively.
Consequently, the effective potential well can accommodate more unstable bound states.
Since the squared perturbation eigenfrequencies are real, the modes can be ordered as $\Omega_0^2<\cdots<\Omega_n^2<\cdots$.
The mode with $n=0$ is referred to as the fundamental mode, while those with $n>0$ are called excited modes.
Since the fundamental mode has the largest exponential growth rate, it generally dominates the dynamical evolution of the system.
As shown in figure \ref{fig:3-4}(b), the radially rescaled eigenfunction of the fundamental mode $n=0$ is node-free and decreases monotonically with increasing radius.
For an excited mode labeled by $n$, the value of $n$ corresponds exactly to the number of radial nodes, resembling the geometric structure of an excited $Q$-ball \cite{Mai:2012cx,Loginov:2020xoj,Almumin:2021gax}.
In contrast, $Q$-balls on the thick-wall side $\omega\in(\omega_c,\omega_+)$ exhibit dynamical stability because the perturbation spectrum contains no negative eigenvalues.

\begin{figure}
	\centering
	\includegraphics[width=.505\linewidth]{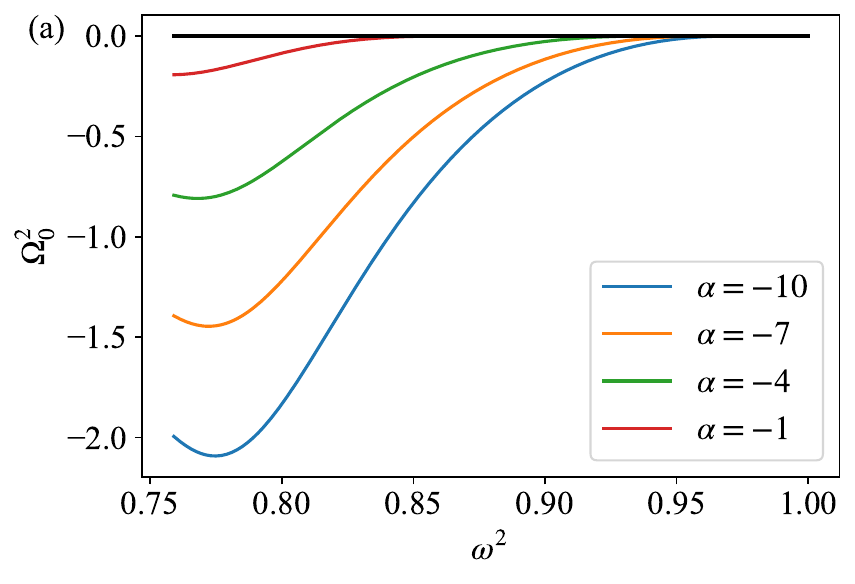}
	\includegraphics[width=.4805\linewidth]{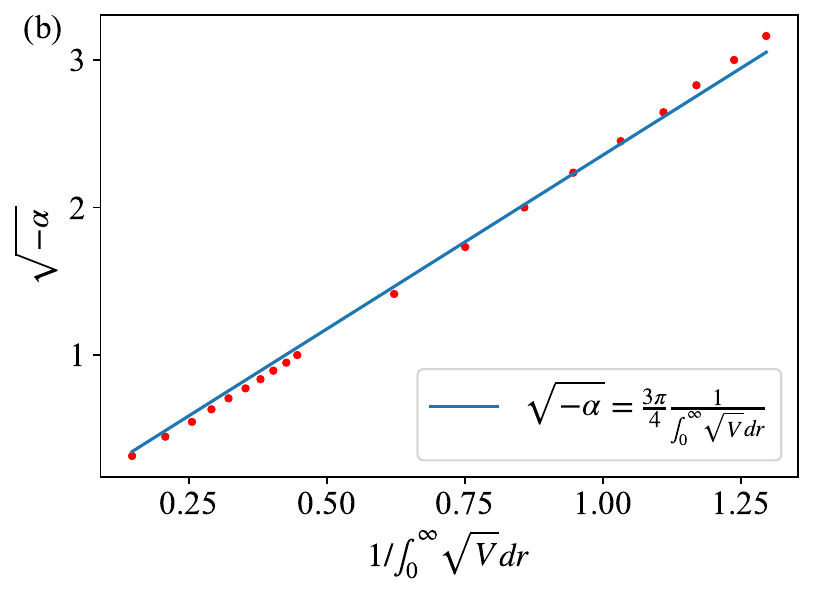}
	\caption{(a): The fundamental mode $\Omega^{2}_{0}$ as a function of the $Q$-ball oscillation frequency $\omega^{2}$ for different coupling parameters, represented by curves of different colors.  (b): The relationship between $\sqrt{-\alpha}$ and $1/\int_{0}^{\infty}\sqrt{V}dr$ at the threshold of tachyonic instability.}
	\label{fig:5-6}
\end{figure}

Figure \ref{fig:5-6}(a) illustrates the effect of the coupling parameter $\alpha$ on the stability of the system by showing the unstable fundamental mode $\Omega^{2}_{0}$ as a function of the $Q$-ball oscillation frequency for different values of the coupling parameter.
It can be observed that, for a given $Q$-ball, there exists a critical coupling strength beyond which tachyonic instability sets in.
The instability strength, characterized by the exponential growth rate Im$[\Omega]$, increases with the magnitude of the coupling parameter.
Meanwhile, the critical oscillation frequency $\omega_{c}$ separating the stable and unstable regions shifts toward the thick-wall limit as the coupling strength increases, leading to a gradual reduction in the stability region.
Furthermore, we find that the threshold for the onset of tachyonic instability approximately satisfies the following relation:
\begin{equation}
	\sqrt{-\alpha} = \frac{3\pi}{4}\frac{1}{\int_{0}^{\infty}\sqrt{V}dr},\label{eq:3.6}
\end{equation}
as shown in figure \ref{fig:5-6}(b).

Such a relation can be understood within the WKB approximation.
The perturbation equation (\ref{eq:3.4}) can be rewritten as
\begin{equation}
	\frac{d^{2}}{dr^{2}}\delta\Phi(r) +p(r)\delta\Phi(r) = 0,\label{eq:3.7}
\end{equation}
with
\begin{equation}
	p(r)=\Omega^{2}-\alpha V(\chi(r)).
\end{equation}
Suppose that the function $p(r)$ has a simple zero at $r=r_{c}$, such that $p(r_{c})=0$ and $p'(r_{c})<0$.
In this case, the perturbation function $\delta\Phi(r)$ exhibits exponential behavior in the exterior region $r>r_{c}$ and oscillation behavior in the interior region $r<r_{c}$.
Imposing the boundary conditions $\delta\Phi(0)=\delta\Phi(\infty)=0$, the WKB solutions in the two regions take the form
\begin{equation}
	\delta\Phi(r) \propto \begin{cases}
		\left(-p(r)\right)^{-1/4}\exp\left[-\int_{r_{c}}^{r}\sqrt{-p(s)}ds\right],
		& r>r_{c},\\
		p(r)^{-1/4}\sin\left[\int_{0}^{r}\sqrt{p(s)}ds\right],
		&  r<r_{c}.
	\end{cases} 
\end{equation}
We next examine the connection conditions at the turning point $r=r_{c}$.
Expanding the function $p(r)$ around $r=r_{c}$ and retaining only the linear term gives
\begin{equation}
	p(r)=p'(r_{c})\left(r-r_{c}\right),
\end{equation}
and introducing the dimensionless variable
\begin{equation}
	x=\left(-p'(r_{c})\right)^{1/3}\left(r-r_{c}\right),
\end{equation}
the perturbation equation (\ref{eq:3.7}) further reduces to the standard Airy equation
\begin{equation}
	\frac{d^{2}}{dx^{2}}\delta\Phi(x) -x\delta\Phi(x) = 0,
\end{equation}
whose general solution is
\begin{equation}
	\delta\Phi = c_{1} \text{Ai}(x)+c_{2}\text{Bi}(x).
\end{equation}
For the exterior region $x>0$, the first solution $\text{Ai}(x)$ decays exponentially, whereas the second solution $\text{Bi}(x)$ grows exponentially.
To satisfy the decay boundary condition at infinity $\delta\Phi(r\rightarrow\infty)=0$, we must set $c_{2}=0$.
Thus, near the turning point, the perturbation function takes the form
\begin{equation}
	\delta\Phi = c_{1} \text{Ai}(x).
\end{equation}
We then match the asymptotic behavior of the perturbation in the interior and exterior regions using the asymptotic expansions of the Airy function
\begin{equation}
	\text{Ai}(x)\propto\begin{cases}
		\dfrac{1}{2\sqrt{\pi}}x^{-1/4}
		e^{-\frac{2}{3}x^{3/2}},
		& x\gg 1,\\
		\dfrac{1}{\sqrt{\pi}}(-x)^{-1/4}
		\sin\left(\dfrac{2}{3}(-x)^{3/2}+\dfrac{\pi}{4}\right),
		& x\ll -1.
	\end{cases}
\end{equation}
Due to $p(r)\propto-x$ in the vicinity of the turning point, the power-law prefactors in the Airy function asymptotics agree with those in the corresponding WKB solutions.
It therefore remains to match the exponential and oscillation behaviors separately in the exterior and interior regions.
In the exterior region $r>r_{c}$, we have
\begin{equation}
	\int_{r_{c}}^{r}\sqrt{-p(s)}ds=\frac{2}{3}\sqrt{-p'(r_{c})}\left(r-r_{c}\right)^{3/2}=\frac{2}{3}x^{3/2}.
\end{equation}
Therefore, the exterior solution automatically satisfies the connection condition.
In the interior region $r<r_{c}$, the phase integral can be expressed as
\begin{equation}
	\int_{0}^{r}\sqrt{p(s)}ds=\int_{r_{c}}^{r}\sqrt{p(s)}ds+\int_{0}^{r_{c}}\sqrt{p(s)}ds=-\frac{2}{3}(-x)^{3/2}+\int_{0}^{r_{c}}\sqrt{p(s)}ds,
\end{equation}
leading to the connection condition
\begin{equation}
	\int_{0}^{r_{c}}\sqrt{p(s)}ds=\left(\frac{3}{4}+n\right)\pi,\quad n=0,1,2\cdots.
\end{equation}
At the threshold of tachyonic instability $\Omega^{2}=0$, the turning point moves to infinity $r_{c}\rightarrow\infty$.
In this limit, for the fundamental mode $n=0$, the above connection condition yields the following criterion for the onset of tachyonic instability
\begin{equation}
	\int_{0}^{\infty}\sqrt{-\alpha V(\chi(r))}dr=\frac{3}{4}\pi.
\end{equation}
This is precisely relation (\ref{eq:3.6}).

\section{Nonlinear dynamics of spontaneous scalarization}\label{sec:IV}
In the previous section, we demonstrated using linear perturbation theory that, for a given $Q$-ball nonminimally coupled to a real scalar field, there exists a critical coupling strength beyond which the $Q$-ball becomes tachyonically unstable.
Moreover, the instability becomes increasingly pronounced as the coupling strength increases.
A natural question is what the end state of this dynamical instability is.
To address this question, in this section, we systematically investigate the nonlinear dynamics triggered by the tachyonic instability through fully nonlinear numerical simulations.

\begin{figure}
	\centering
	\includegraphics[width=\linewidth]{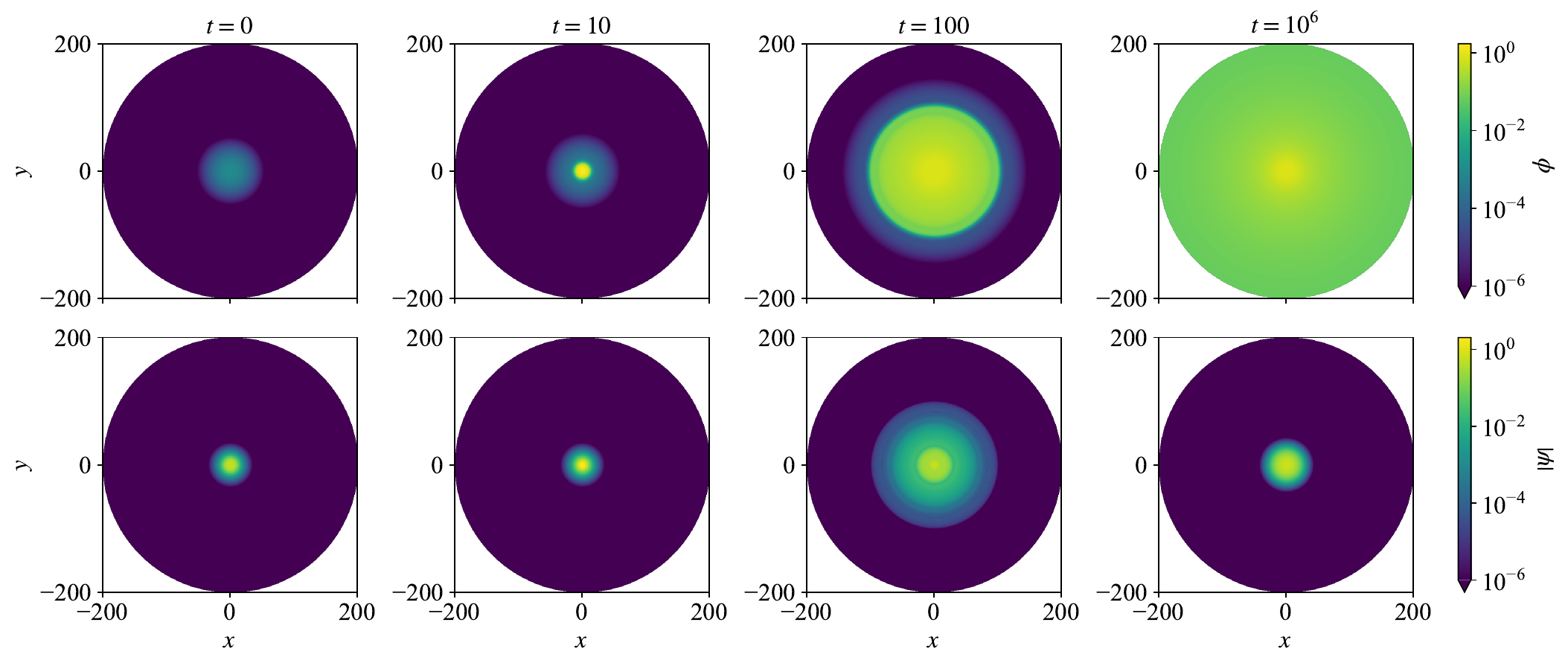}
	\caption{Radial profiles of the real scalar field (top panel) and the amplitude of the complex scalar field (bottom panel) at different times during the spontaneous scalarization process.}
	\label{fig:7}
\end{figure}

We consider a $Q$-ball with an oscillation frequency of $\omega^{2}=0.8$ as an example and impose a small Gaussian perturbation on the real scalar field against the $Q$-ball background, with the initial profile given by
\begin{equation}
	\phi(0,r)=10^{-3}e^{-(r/20)^{2}},\quad \partial_{t}\phi(0,r)=0,\quad\psi(0,r)=\chi(r),\quad \partial_{t}\psi(0,r)=-i\omega\chi(r).
\end{equation}
The perturbation serves solely to excite the unstable modes, and the nonlinear dynamics of spontaneous scalarization are independent of the specific form of the perturbation.
Figure \ref{fig:7} shows the spatial profiles of the real scalar field and the modulus of the complex scalar field at several time slices.
It clearly illustrates the rapid emergence of a localized configuration of the real scalar field, followed by its continuous outward expansion.
Meanwhile, the spatial profile of the complex scalar field exhibits oscillation behavior characteried by alternating contraction and expansion.

\begin{figure}
	\centering
	\includegraphics[width=.49\linewidth]{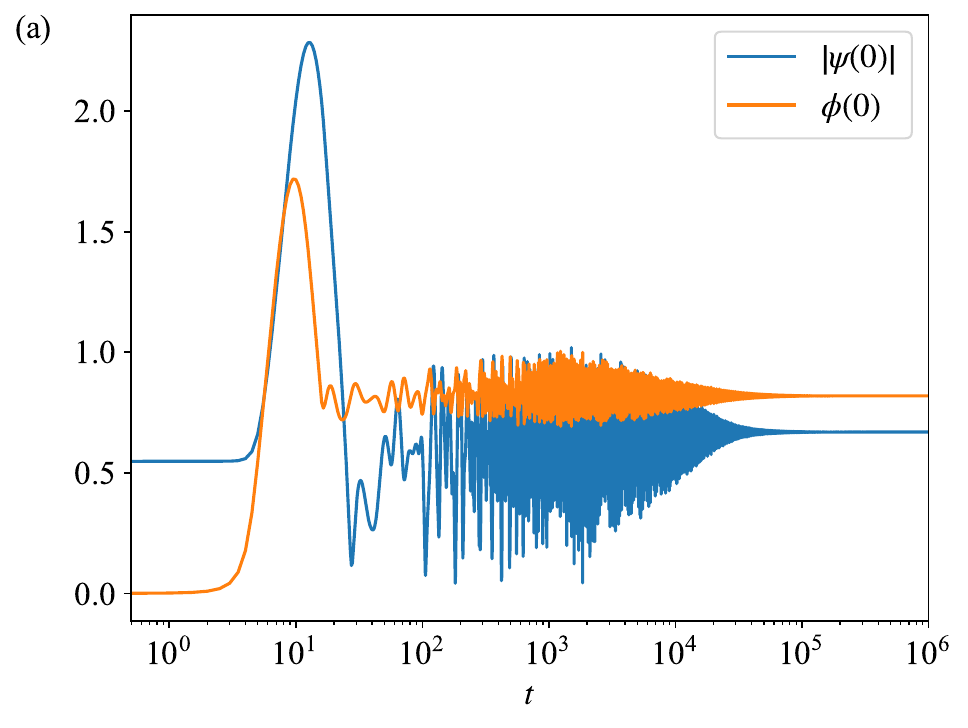}
	\includegraphics[width=.49\linewidth]{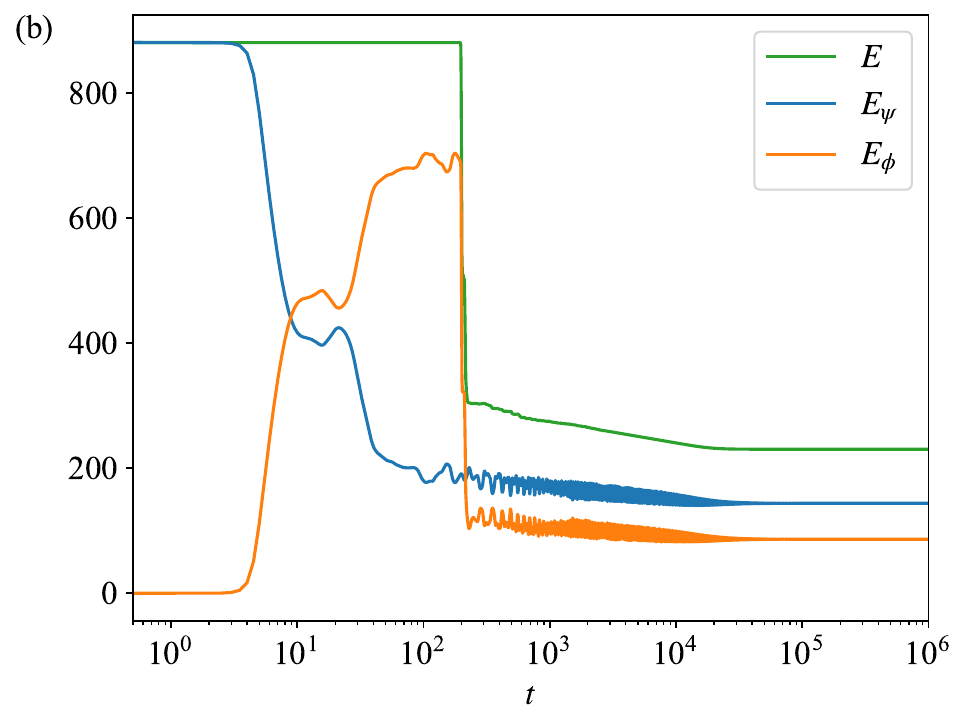}
	\caption{(a): Time evolution of the real scalar field and the amplitude of the complex scalar field at the center. (b): Time evolution of the energies carried by the real and complex scalar fields, together with the total energy of the system. All energies are integrated over the numerical domain $r\in[0,200]$.}
	\label{fig:8}
\end{figure}

Further details of the dynamics are presented in figure \ref{fig:8}, which shows the time evolution of the real and complex scalar fields at the center, as well as the time evolution of the energies carried by the two scalar fields and the total energy of the system.
It can be seen that the scalarization dynamics of the $Q$-ball can be divided into three stages.
In the first stage, the tachyonic instability modes of the systems are excited by the initial perturbation, driving both the real and complex scalar fields to grow exponentially.
After reaching an oversaturated state, both scalar fields enter the second stage, characterized by rapid decay, which eventually brings the system close to a new equilibrium state.
In the third stage, the system undergoes persistent and complex oscillations around this new equilibrium state.
Unlike highly dissipative systems such as black holes, in which oscillations exhibit exponential decay, the oscillation amplitude in the present system initially tends to increase before subsequently decaying, until the system eventually settles into a stationary configuration.
During the first and second stages, the total energy of the system is conserved.
However, energy is transferred between the real and complex scalar fields, as evidenced by an increase in the energy carried by the real scalar field and a decrease in that carried by the complex scalar field.
This indicates that the scalarization dynamics involves the real scalar field extracting energy from the $Q$-ball background.
In the third stage, the two scalar fields continue to exchange small amounts of energy as the system oscillates around the new equilibrium state.
At a certain point, the energy carried by the real scalar field decreases sharply, while that carried by the complex scalar field remains nearly unchanged, resulting in a substantial decrease in the total energy of the system.
This behavior arises because the rapid changes in the real scalar field configuration during the first and second stages generate an outward-propagating scalar wave that carries away a substantial amount of energy.
This scalar radiation eventually crosss the boundary of the numerical domain, which is set at $r=200$, causing the total energy within the computational domain to decrease abruptly.
The total energy integrated over the entire space remains conserved.
However, a substantial fraction of it is in the form of scalar waves rather than being contained in the stationary field configuration; in other words, it no longer belongs to the $Q$-ball system.
Subsequently, a small amount of scalar radiation continues to escape, leading to a gradual decrease in both the total energy and the energy carried by the real scalar field until the system reaches its final state.
In sharp contrast, owing to its self-interactions, the complex scalar field remains localized throughout the dynamical evolution, as shown in figure \ref{fig:7}, with only a small amount of radiation escaping.
Therefore, the decrease in the total energy during scalarization is attributable to the extraction of energy from the complex scalar field by the real scalar field, part of which is converted into scalar radiation and carried away from the system.
Since the complex scalar field remains localized and does not undergo significant particle escape, the total particle number of the system, which is determined solely by the complex scalar field through (\ref{eq:2.9}), remains approximately conserved.
The amount of particle loss is only about $0.01\%-0.05\%$ of the initial particle number.

\begin{figure}
	\centering
	\includegraphics[width=.49\linewidth]{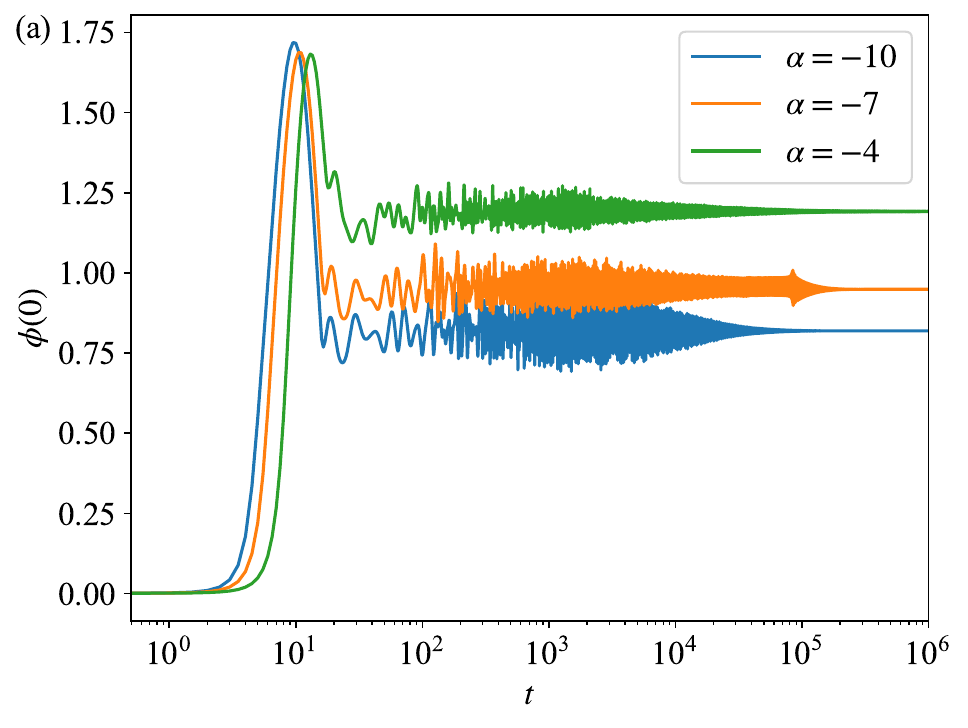}
	\includegraphics[width=.49\linewidth]{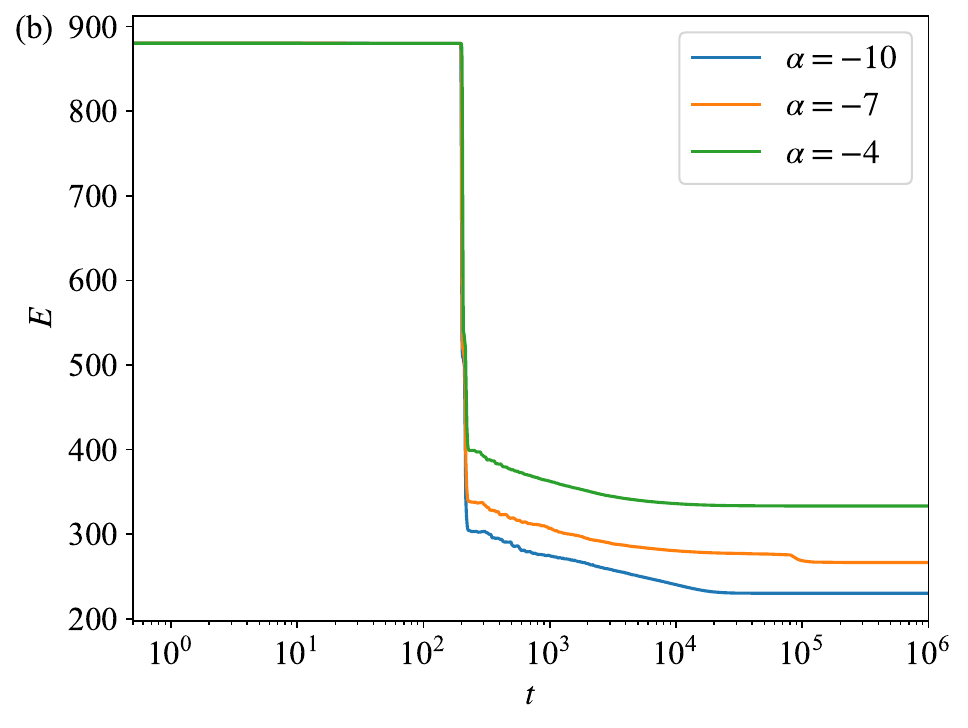}
	\caption{Effects of the coupling parameter on the spontaneous scalarization process, illustrated by the time evolution of the real scalar field at the center (a) and the total energy of the system (b) for different coupling strengths. The total energy is integrated over the numerical domain $r\in[0,200]$.}
	\label{fig:9}
\end{figure}

Figure \ref{fig:9} illustrates the effects of the coupling parameter on the scalarization dynamics, showing the time evolution of the real scalar field at the center and the total energy of the system for different coupling strengths.
As the coupling strength increases, the resulting enhancement of the tachyonic instability causes the real scalar field to reach its oversaturation state more rapidly and with a larger amplitude.
However, the amplitude of the real scalar field in the final state decreases with increasing coupling strength.
Meanwhile, the energy lost by the system increases with the coupling strength.
These results indicate that a stronger coupling accelerates the scalarization dynamics and enhances the efficiency of energy extraction by the real scalar field.

\section{Scalarized Q-balls}\label{sec:V}
In the previous section, we obtained a new soliton solution through the scalarization dynamics induced by the tachyonic instability.
This solution consists of a real scalar condensate coexisting with a $Q$-ball, which we refer to as a scalarized $Q$-ball.
In this section, we further investigate the field profiles of these solutions and the relationships among their physical quantities.

\begin{figure}
	\centering
	\includegraphics[width=.49\linewidth]{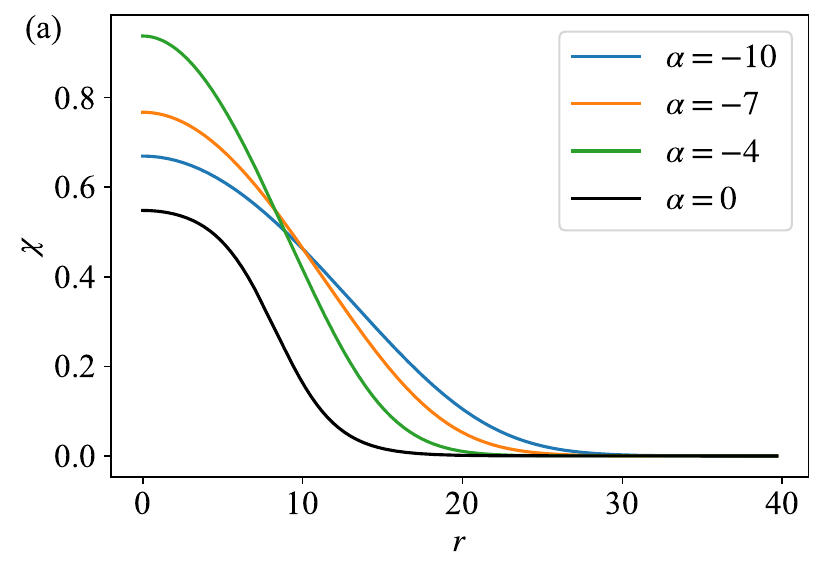}
	\includegraphics[width=.49\linewidth]{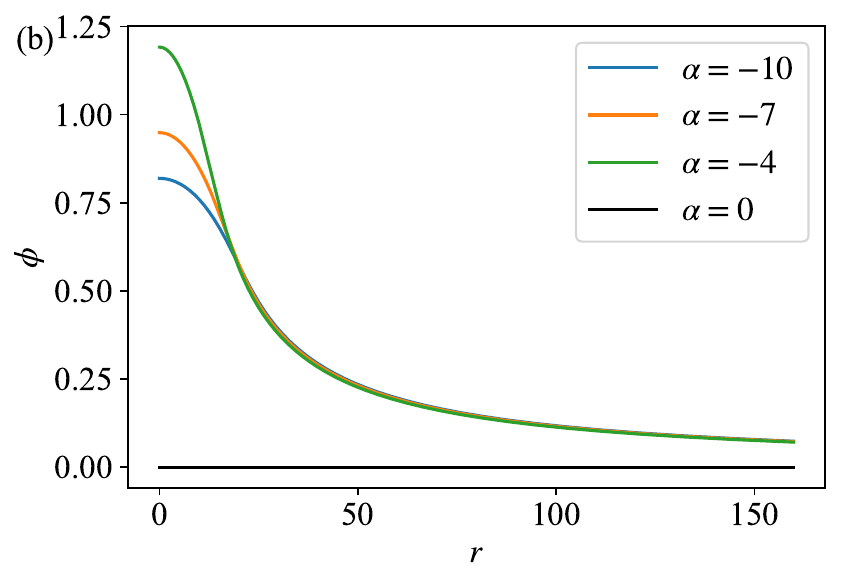}
	\includegraphics[width=.49\linewidth]{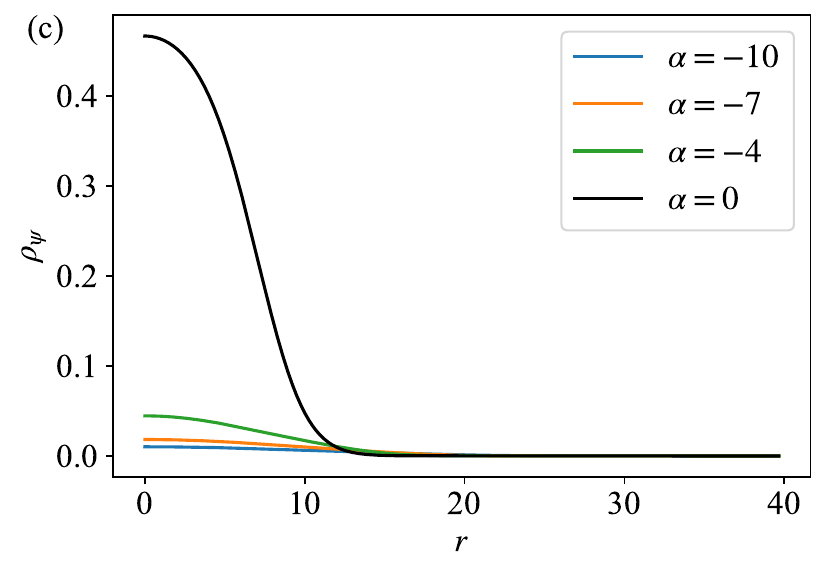}
	\includegraphics[width=.49\linewidth]{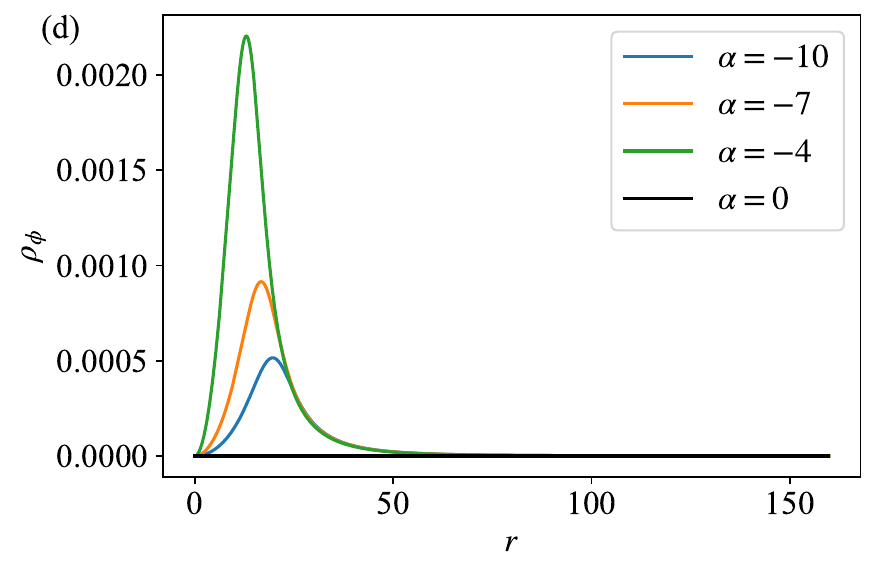}
	\includegraphics[width=.49\linewidth]{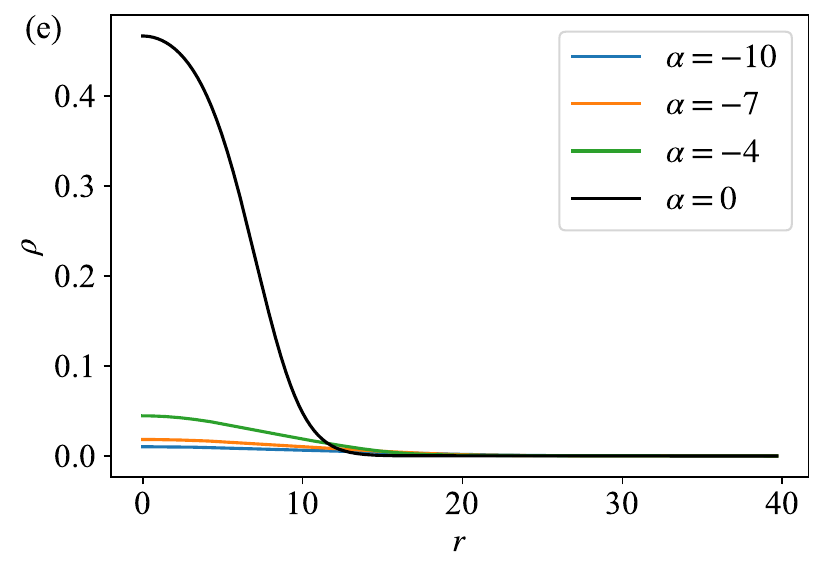}
	\includegraphics[width=.49\linewidth]{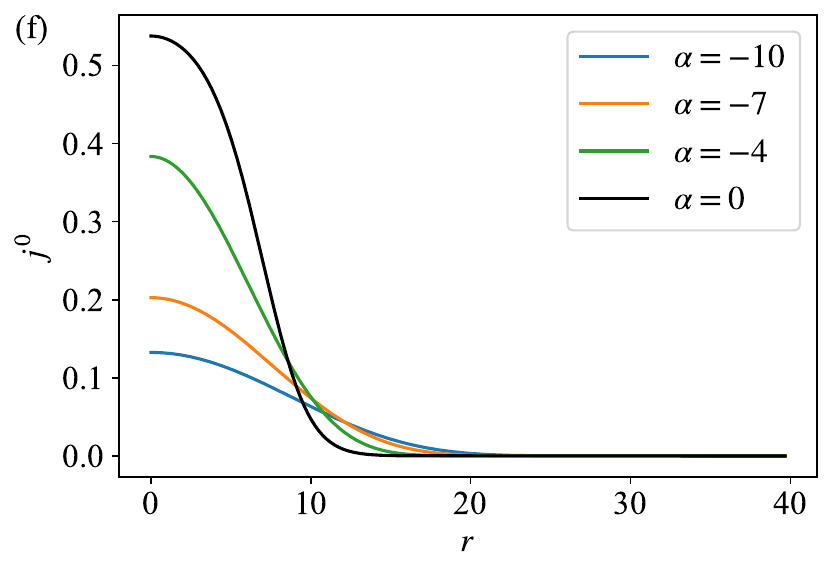}
	\caption{Radial profiles of scalarized $Q$-balls with the same particle number as the $Q$-ball with oscillation frequency $\omega^{2}=0.8$: (a) the modulus of the complex scalar field $\chi$, (b) the real scalar field $\phi$, (c) the energy density of the complex scalar field $\rho_{\psi}$, (d) the energy density of the real scalar field $\rho_{\phi}$, (e) the total energy density of the system $\rho$, and (f) the particle-number density $j^{0}$. Curves of different colors correspond to scalarized $Q$-balls with coupling strengths $\alpha=-10,\ -7,\ -4$, whose oscillation frequencies are $\omega^{2}=0.021875,\ 0.029626,\ 0.047554$. The curve for $\alpha=0$ represents the initial $Q$-ball.}
	\label{fig:12-17}
\end{figure}

Figure \ref{fig:12-17} shows the radial field profiles of scalarized $Q$-balls with the same particle number as the $Q$-ball with oscillation frequency $\omega^{2}=0.8$ for different coupling strengths.
Since the total particle number is approximately conserved during the scalarization dynamics, these scalarized $Q$-balls also represent the final states reached by the $Q$-ball after scalarization at the corresponding coupling strengths.
First, the complex scalar field in a scalarized $Q$-ball, as in a $Q$-ball, can be expressed in a separated form with a constant phase frequency $\psi=e^{-i\omega t}\chi(r)$.
Second, compared with the $Q$-ball, the complex scalar field in the scalarized $Q$-ball has both a larger amplitude and a broader radial profile, as shown in figure \ref{fig:12-17}(a), indicating that the complex scalar field expands during the scalarization process.
However, the energy density carried by the complex scalar field is substantially lower than that of the $Q$-ball, as shown in figure \ref{fig:12-17}(c).
As demonstrated by the dynamical evolution in the previous section, this energy is extracted by the real scalar field.
Despite the expansion of the complex scalar field in the scalarized $Q$-ball, its oscillation frequency is much lower than that of the $Q$-ball.
For example, for the coupling strengths $\alpha=-10,\ -7,\ -4$ shown in the figure, the corresponding frequencies are $\omega^{2}=0.021875,\ 0.029626,\ 0.047554$, respectively.
Consequently, the particle-number density becomes lower in the interior but extends over a broader radial range, as shown in figure \ref{fig:12-17}(f).
The integrated particle number nevertheless remains unchanged.

The real scalar field, in contrast, is not confined within the complex scalar field but exhibits a much broader spatial distribution, as shown in figure \ref{fig:12-17}(b).
This behavior arises because the effective mass of the real scalar field vanishes at spatial infinity, giving rise to an asymptotic decay of the form $\phi\propto r^{-1}$, whereas the complex scalar field has a finite mass and therefore decays exponentially.
As the coupling strength increases, the amplitude of the real scalar field and the energy it carries both decrease, as shown in figure \ref{fig:12-17}(d).
This indicates that, although a stronger coupling enables the real scalar field to extract more energy from the $Q$-ball background, a larger fraction of the extracted energy is converted into scalar radiation and carried away.
As a result, the energy retained by the real scalar field in the final scalarized $Q$-ball is actually smaller.
On the other hand, compared with the complex scalar field, the real scalar field carries much less energy within the soliton.
Consequently, the total energy density in the interior of the soliton is approximately dominated by the contribution from the complex scalar field, as shown in figure \ref{fig:12-17}(e).
In the exterior region, however, the energy density is entirely dominated by the real scalar field, owing to its much broader spatial distribution.

\begin{figure}
	\centering
	\includegraphics[width=.49\linewidth]{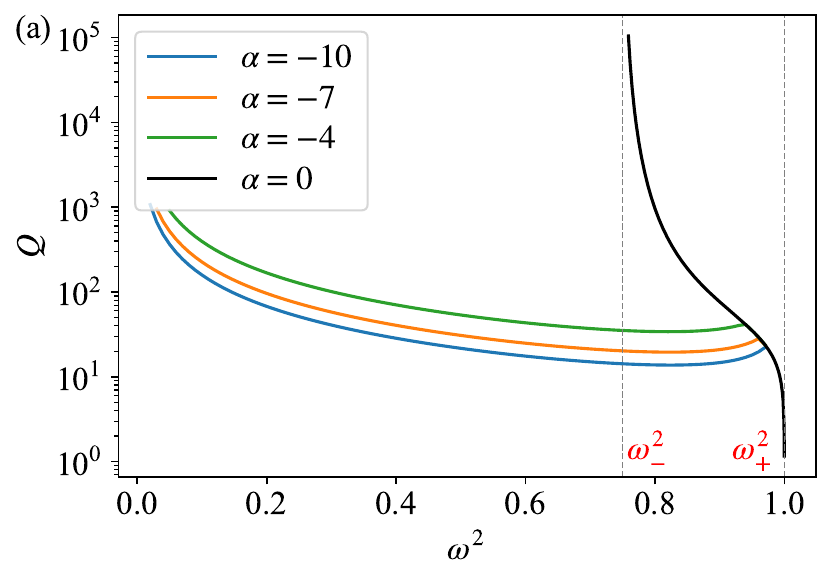}
	\includegraphics[width=.49\linewidth]{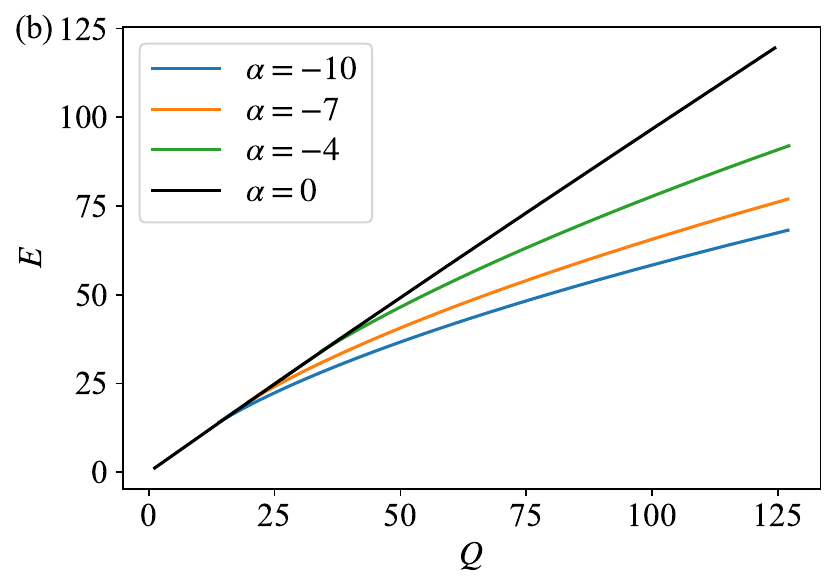}
	\caption{Phase diagrams of $Q$-balls and scalarized $Q$-balls. (a): The particle number $Q$ as a function of the oscillation frequency $\omega^{2}$. (b): The total energy $E$ as a function of the particle number $Q$. Curves of different colors correspond to scalarized $Q$-balls with coupling strengths $\alpha=-10,\ -7,\ -4$. The curve for $\alpha=0$ represents the $Q$-ball.}
	\label{fig:18-19}
\end{figure}

Figure \ref{fig:18-19} illustrates the relationships between the physical quantities of $Q$-balls and scalarized $Q$-balls.
As discussed in section \ref{sec:II}, the existence range of $Q$-ball is bounded by finite lower and upper limits, $\omega^{2}_{-}<\omega^{2}<\omega^{2}_{+}$, corresponding to the thin-wall and thick wall limits, respectively.
For the model considered in this work, these limits are $\omega^{2}_{-}=0.75$ and $\omega^{2}_{+}=1$.
As shown in figure \ref{fig:18-19}(a), the scalarized $Q$-ball branch originates from the $Q$-ball branch, with the crossover point depending on the coupling strength.
It then extends beyond the thin-wall limit and approaches the limit $\omega^{2}=0$.
This result indicates that scalarized $Q$-balls do not share the same existence conditions as $Q$-balls.
Figure \ref{fig:18-19}(b) shows the total energy of the system as a function of particle number.
In the region where $Q$-balls and scalarized $Q$-balls coexist, the energy of a scalarized $Q$-ball is always lower than that of a $Q$-ball with the same particle number.
Thus, in this region, the $Q$-ball represents an excited state with higher energy and is dynamically unstable, allowing it to evolve spontaneously into the lower-energy ground state, namely, the scalarized $Q$-ball.
This transition constitutes the scalarization dynamics studied in this work.

\section{Conclusion and discussion}\label{sec:VI}
Non-topological solitons exhibits similarities to compact objects in many respects.
Among them, spontaneous scalarization has been extensively studied in the context of compact objects, where it manifests as the spontaneous formation of a scalar field around a compact object.
In this work, we demonstrate that this phenomenon can also occur in soliton systems.
Specifically, we provide a comprehensive investigation of the spontaneous scalarization of $Q$-balls through linear stability analysis, fully nonlinear dynamical simulations, and the construction of stationary configurations.

Regarding the stability analysis, we find that when a $Q$-ball is nonminimally coupled to a real scalar field, it develops a tachyonic instability once the coupling strength exceeds a critical value.
This instability arises because the self-interaction inside the $Q$-ball provides an effective potential well for the real scalar field, allowing unstable bound states to form.
As the coupling strength increases, both the number of unstable modes and the growth rate of the instability, characterized by the imaginary part of the fundamental mode, increase.
Furthermore, we establish a quantitative relation between the critical coupling strength and the self-interaction potential of the $Q$-ball, which is in good agreement with the WKB approximation.

Regarding the nonlinear dynamics, we take a $Q$-ball as the initial state in the regime where the coupling strength exceeds the critical value and introduces a small perturbation to the real scalar field to trigger the tachyonic instability.
During the real-time dynamics, the real scalar field dynamically develops around the $Q$-ball and extracts a substantial amount of energy from it.
The growth of the real scalar field gradually saturates, after which the system relaxes to a new equilibrium state in which the $Q$-ball coexists with the real scalar field.
We further find that the energy extracted by the real scalar field is not entirely confined within the resulting configuration but is partly carried away by scalar radiation.
Consequently, the final scalarized $Q$-ball has a lower energy and is thermodynamically favored.
Moreover, the fact that the system dynamically settles into this equilibrium configuration demonstrates its dynamical stability.

Finally, regarding the stationary configurations, we construct the field profiles of scalarized $Q$-balls and compare them with those of ordinary $Q$-balls.
Although the real scalar field carries relatively little energy, its presence not only significantly modifies the configuration of the complex scalar field and the spatial distributions of its energy and particle-number densities, but also extends the existence domain of the soliton.
We further compare the energies of $Q$-balls and scalarized $Q$-balls at fixed particle number.
In the region where the two branches coexist, scalarized $Q$-balls always have lower energy and therefore represent the ground state, whereas ordinary $Q$-balls, being higher in energy, corresponding to excited states.
Spontaneous scalarization can thus be understood as a dynamical transition from the excited state to the ground state, accompanied by the release of energy.

These results demonstrate, on the one hand, that solitons may possess additional degrees of freedom, such as an accompanying real scalar field, and, on the other hand, the universality of spontaneous scalarization.
In this work, we have focused on spherically symmetric $Q$-balls with a global $U(1)$ symmetry.
A natural extension would be to investigate charged \cite{Lee:1988ag} and rotating \cite{Volkov:2002aj} configurations, thereby exploring how the repulsive effects associated with electric charge and angular momentum affect spontaneous scalarization.
Furthermore, solitons admit various topological configurations, such as $Q$-rings \cite{Axenides:2001pi}, making the influence of topology on spontaneous scalarization another interesting direction for future research.
Beyond these possibilities, the universality of spontaneous scalarization also motivates us to investigate whether localized solutions composed of other types of matter fields can undergo similar scalarization processes.
Moreover, recent studies have shown that the scalarization transition of compact objects can be understood within the framework of Landau theory \cite{Khalil:2019wyy,Unluturk:2025zie,Huang:2025dgc,Li:2025mhy,Sun:2026wmi}, raising the question of whether a similar description also applies to soliton systems.
We leave these questions for future work.

\section*{Acknowledgement}
This work is supported by the National Natural Science Foundation of China (grant No.\,12447129, No.\,12525503, No.\,12588101, and No.\,12447101), and the “Young Talent Support Plan”of Xi’an Jiaotong University.

\bibliographystyle{JHEP}
\bibliography{references}

\end{document}